\pdfoutput=1
\documentclass[10pt,amsmath,amssymb,aps,prx,superscriptaddress,floatfix,longbibliography,twocolumn]{revtex4-2}
\usepackage{silence}
\usepackage{graphicx}
\graphicspath{{fig/}}
\usepackage{hyperref}
\usepackage{amsmath}
\usepackage{xr}
\usepackage[bb=libus]{mathalpha}
\usepackage{xcolor}
\usepackage[xparse]{tcolorbox}
\usepackage[normalem]{ulem}
\usepackage{lineno}
\usepackage{braket}
\definecolor{purple1}{HTML}{a156f0}

\definecolor{blue1}{HTML}{3f76b5}
\definecolor{green}{HTML}{36ba2b}

\newcounter{para}
\definecolor{needswork}{HTML}{D9730D}
\newcommand{\para}{\par\refstepcounter{para}\textbf{{\color{cyan}[\thepara]}}\space}
\renewcommand{\para}{\par}

\newcommand{\xCornell}{Department of Physics, Cornell University, Ithaca, NY, USA}

\begin{document}

\title{Quantum circuit compilation as learned control of atom world lines}
\author{Hyejin Kim}
\affiliation{\xCornell}
\author{Yichen Xu}
\affiliation{\xCornell}
\author{Eun-Ah Kim}\thanks{Corresponding author: eun-ah.kim@cornell.edu}
\affiliation{\xCornell}

\begin{abstract}
On a reconfigurable neutral-atom array, compiling a quantum circuit amounts to weaving atom world lines to optimally realize prescribed entangling gates.
The physical costs of transport errors and decoherence associated with a given weave are a functional of the full world-line schedule.
Here we introduce the Neutral Atom Compiler Agent (NACA), a reinforcement-learning compiler that constructs complete, physically admissible atom-transport schedules.
NACA plans out each physical transport stroke as a series of admissible moves on a fictitious clock, jointly choosing destinations and concurrent movements.
Warm-started from heuristic demonstrations, it learns to improve schedules using a fidelity model parameterized from hardware demonstrations.
We show that NACA achieves higher modeled fidelity than a routing-aware heuristic compiler on Shor-code state preparation, with a 23\% gain at 81 qubits.
We also highlight native three-qubit gate compilation, which yields a four-order-of-magnitude advantage over heuristics for ripple-carry adder circuits on 118 qubits.
Beyond head-to-head advantages on specific circuits, NACA shows versatility through transfer.
Specifically, frozen checkpoints from Shor-code training transfer to larger registers, other circuit families, and native three-qubit gates without further training.
Beyond prefixed circuits, this transferability lets us apply NACA to different circuits preparing the 64-qubit GHZ state to reveal when the benefit of reducing circuit depth runs out.
Together, these results establish learned transport scheduling as a tool for circuit--compiler co-design and as a setting for physical artificial intelligence (AI) in weaving atom world-line bundles based on physical reality determining admissible actions and their costs.
\end{abstract}

\maketitle

\section{Introduction}\label{sec:introduction}

\para
To predict how nature behaves, much of theoretical physics rests on finding trajectories that extremize a functional, be it an action of a mechanical path or that of a large-$N$ field theory.
That same variational and Hamilton--Jacobi perspective shaped optimal control, dynamic programming~\cite{bellman1957dp,pontryagin1962}, and modern reinforcement learning (RL)~\cite{bertsekas1996ndp,sutton2018rl}, carrying analytical mechanics into control theory~\cite{kappen2005linear,todorov2009efficient}.
Optimal compilation on a reconfigurable neutral-atom array inverts the variational problem from a physicist's perspective while dealing with a bundle of atom world lines, as it is a control problem.
Rather than predicting nature's path, the compiler must weave atom world lines to realize prescribed entangling encounters at minimal physical cost, a coupled search over complete histories in which each move alters both the accumulated error and the trajectories still accessible.

\begin{figure*}[ht]
\centering
\includegraphics[width=\linewidth]{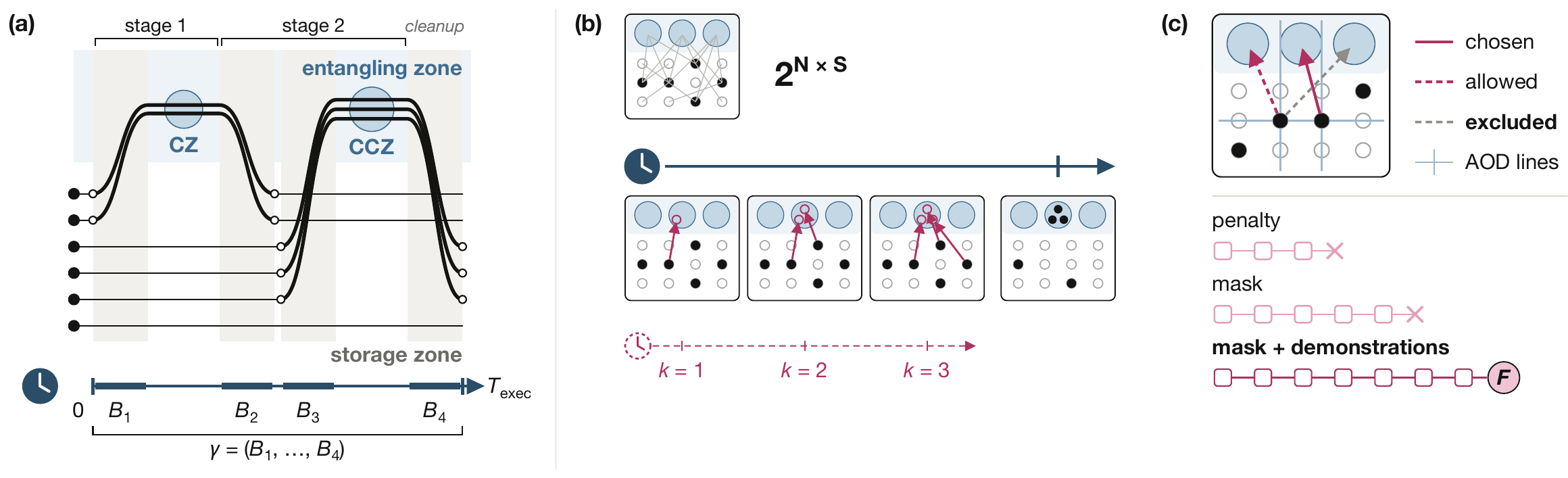}
\caption{
{\bf Neutral-atom compilation as weaving world lines one stroke at a time.}
Panel (a) illustrates the compiler-agnostic compilation problem, whereas panels (b) and (c) show how NACA constructs executable schedules; throughout, slate blue denotes device and circuit elements, and raspberry denotes NACA.
(a) Schematic of compilation on a reconfigurable neutral-atom array, tracing atom world lines from $0$ to $T_{\mathrm{exec}}$ on the device clock (solid).
Brackets indicate circuit stages, and shaded bands mark the transport batches $B_m$ of a compilation $\gamma=(B_1,\ldots,B_4)$.
Thick and thin segments denote atoms held in movable (AOD) and stationary traps, respectively, with open circles marking trap transfers ($n_{\mathrm{tr}}=10$).
(b) Top: for $N$ atoms and $S$ sites, the $N\times S$ atom--site pairs yield $2^{N\times S}$ candidate batches.
Bottom: NACA builds each batch over steps $k$ in fictitious time (dashed clock), adding one atom--site pair per step; all moves in the completed batch then execute together on the device clock (solid).
(c) Top:
selecting the solid move rules out the gray move that would reverse column order.
Bottom: each row follows successive batches (squares) to either a stall (cross) or a complete schedule with modeled fidelity $F$ (circle).
}
\label{fig:1}
\end{figure*}

\para
Neutral-atom arrays combine scalable qubit registers with reconfigurable connectivity through coherent atom transport~\cite{bluvstein2022quantum,bluvstein2024logical}.
In a zoned architecture, atoms move between storage and entangling zones, where global laser pulses implement native two- or three-qubit gates on atoms within a Rydberg blockade radius~\cite{evered2023high}.
The circuit determines which atom world lines must meet and in what order. However, the compiler governs their intervening motion [Fig.~\ref{fig:1}(a)].
Ultimately, the physical cost depends on the full transport schedule.
Atoms sharing acousto-optic-deflector rows or columns must maintain their ordering as they move, so reordering requires extra trap transfers that add errors.
Meanwhile, every atom, including those idle in storage, continues to dephase throughout execution.
Hence, the quest for optimization pits saving transfers against shortening execution.
Moreover, a placement favorable for one gate can constrain the movements needed for later gates.
Because exact optimization becomes intractable as circuit size grows, the community relies on scalable heuristics that divide placement and routing into separate stage-by-stage steps~\cite{lin2025reuse,stade2025routing,stade2025search}.
However, with destinations fixed before constructing the transport batches, heuristic compilers are limited in their ability to trade immediate savings against later costs.

\para
Optimizing atom transport over an entire circuit makes neutral-atom compilation an ideal target for physical artificial intelligence (AI).
Learning to act in the physical world typically requires costly online feedback with repeated trial-and-error.
For neutral-atom compilation, however, the physical world enters offline through known kinematic rules and a few measured parameters.
Furthermore, the sequential nature of the schedule invites RL approaches.
The only catch is that simultaneous moves span a combinatorially large space with few admissible choices.
To make matters worse, even admissible steps at a given moment may not complete the entire circuit.
Because of these challenges, existing use of RL for reconfigurable neutral-atom arrays has been limited to choosing the storage layout, leaving movements to be handled separately~\cite{nakaji2025quantum}.
Although RL has been applied to quantum control~\cite{bukov2018rl} and to qubit routing on fixed-connectivity hardware~\cite{pozzi2022using,pascoal2024deep}, the enormous action space of movements in reconfigurable atom arrays requires a representation that makes admissible simultaneous transport accessible to sequential decisions.

\para
Here we introduce the Neutral Atom Compiler Agent (NACA), which directly constructs complete transport schedules by selecting destinations and simultaneous movements under device constraints, guided by a cumulative reward rooted in physical fidelity.
The remainder of the paper is organized as follows.
Section~\ref{sec:naca} describes how NACA embeds device constraints and circuit interactions into its policy and trains offline from heuristic demonstrations and the physical fidelity model.
In Sec.~\ref{sec:results}, we benchmark NACA on Shor-code state preparation and ripple-carry addition, separating transport gains from the advantage of native three-qubit gates.
Section~\ref{sec:circuit-design} tests a frozen policy without retraining on larger circuits, other circuit families, and native three-qubit gates, then uses it to compare alternative GHZ-state constructions and show how the value of shallower circuits depends on the compiler.
Finally, Sec.~\ref{sec:discussion} discusses the broader implications for physical AI and learned, physics-aware circuit--compiler co-design.

\section{Physics-constrained compilation with NACA}\label{sec:naca}

\para
We formulate compilation as maximizing modeled fidelity over the atom world lines that realize all entangling stages of a circuit under device constraints.
In the zoned neutral-atom architecture, stationary traps define a storage zone and an entangling zone [Fig.~\ref{fig:1}(a)].
A global Rydberg pulse illuminates only the entangling zone, leaving storage atoms unaffected while entangling atoms within a blockade radius at the same site in the entangling zone.
One pulse applies a controlled-$Z$ (CZ) gate to atom pairs and a different pulse applies a controlled-controlled-$Z$ (CCZ) gate to triples, making three-qubit gates native~\cite{evered2023high}.
Executing a circuit requires moving atoms between these zones using movable traps formed by crossed acousto-optic deflectors (AODs).
In this setup, each pickup from or drop-off into a stationary trap counts as a trap transfer.
Because AODs act on rows and columns, atoms sharing a row or column move together during one stroke, and rows and columns cannot cross [Fig.~\ref{fig:1}(c)].
Hence, movements must preserve the atom ordering, and one atom's destination restricts which other moves can share the stroke.
We call the set of moves that share one stroke a transport \emph{batch}.

\para
A target circuit specifies which qubits should be entangled in what order.
However, the compiler determines the number of transport batches $M$.
The first step of compilation is to express the circuit in terms of platform- and compiler-native gates.
For instance, a compiler restricted to pairwise gates, such as the routing-aware heuristic~\cite{stade2025routing}, must decompose each CCZ gate into a deeper circuit of CZ and single-qubit gates.
Then, a fixed layering rule maps this ``nativized'' circuit onto entangling stages $\ell=1,\ldots,L$, each consisting of gates executed together.
To prepare a stage, the atoms of every gate must be brought together at an entangling site.
However, because AOD moves must preserve the atom order, preparing a single stage can take multiple batches.
Moreover, cleanup batches must clear the entangling zone at the end of a stage sequence.
Crucially, the compiler must decide the atom \emph{configuration} at each pulse: which entangling site hosts each gate and where every other atom waits outside the entangling zone.
Together, these decisions define a schedule $\gamma=(B_1,\ldots,B_M)$ of transport batches, where each batch $B_m$ specifies atom--destination pairs executable in a single AOD stroke, weaving the world lines of all atoms [Fig.~\ref{fig:1}(a)].

\para
Two features of the problem dictate a surprisingly simple functional form for the physical cost of the world-line weaving.
First, we can treat the gates and their fidelities as independent of the schedule, because atoms move only between global pulses.
Second, we can assign the same fidelity $f_{\mathrm{tr}}$ to every trap transfer and the same dephasing rate $1/T_2$ to every atom, because all atoms are identical.
Treating these errors as independent, we score a schedule $\gamma$ by its modeled fidelity
\begin{equation}
F[\gamma]
=
f_{\mathrm{tr}}^{\,n_{\mathrm{tr}}[\gamma]}
\prod_g f_g \exp\!\left[-\frac{N T_{\mathrm{exec}}[\gamma]}{T_2}\right],
\label{eq:functional}
\end{equation}
where $n_{\mathrm{tr}}$ is the number of trap transfers, $f_g$ is the fidelity of native gate $g$, $N$ is the number of atoms, and $T_{\mathrm{exec}}$ is the total execution time of transport and entangling pulses (single-qubit operations are omitted), with device parameters drawn from hardware demonstrations and conservative estimates where needed (SM section A1).\footnote{For $T_2$ we adopt the 1.5~s coherence time measured with dynamical-decoupling echo pulses~\cite{bluvstein2022quantum}; because a compiled schedule does not guarantee that each atom's motion is echoed, the effective dephasing can be stronger.}
Therefore, a woven world-line bundle $\gamma$ enters Eq.~\eqref{eq:functional} only through two functionals, $n_{\mathrm{tr}}[\gamma]$ and $T_{\mathrm{exec}}[\gamma]$, each a sum over batches.
When the two compete, Eq.~\eqref{eq:functional} sets the physical trade-off between trap transfers and execution time.
A transfer affects only the atom being transferred.
On the other hand, every atom in the register dephases during execution, so execution time weighs more heavily as the register grows (SM section A3).
However, this trade-off should be considered across the entire world-line bundle rather than stroke by stroke.

\para
Exact compilation searches over all possible schedules, whose number grows combinatorially with atom count in every batch and compounds from batch to batch.
Hence, exact solvers limited the search to using only circuit depth or stage count as objectives for at most 17 atoms~\cite{tan2024compiling,stade2025optimal}.
Scalable heuristic compilers tackle the problem by fixing the cross-section of the world-line bundle at each pulse into a configuration choice using stage-local estimates, one entangling stage at a time~\cite{tan2025compilation,lin2025reuse,stade2025routing,stade2025search} (SM section A2 and Fig.~S1).
A fixed configuration determines starting and ending points of every moving atom. Routing then groups these moves into AOD strokes but cannot revise the placement.
Thus, every cross-section is pinned before any batch is constructed, without Eq.~\eqref{eq:functional} guiding either placement or routing.

\begin{figure*}[ht]
\centering
\includegraphics[width=\linewidth]{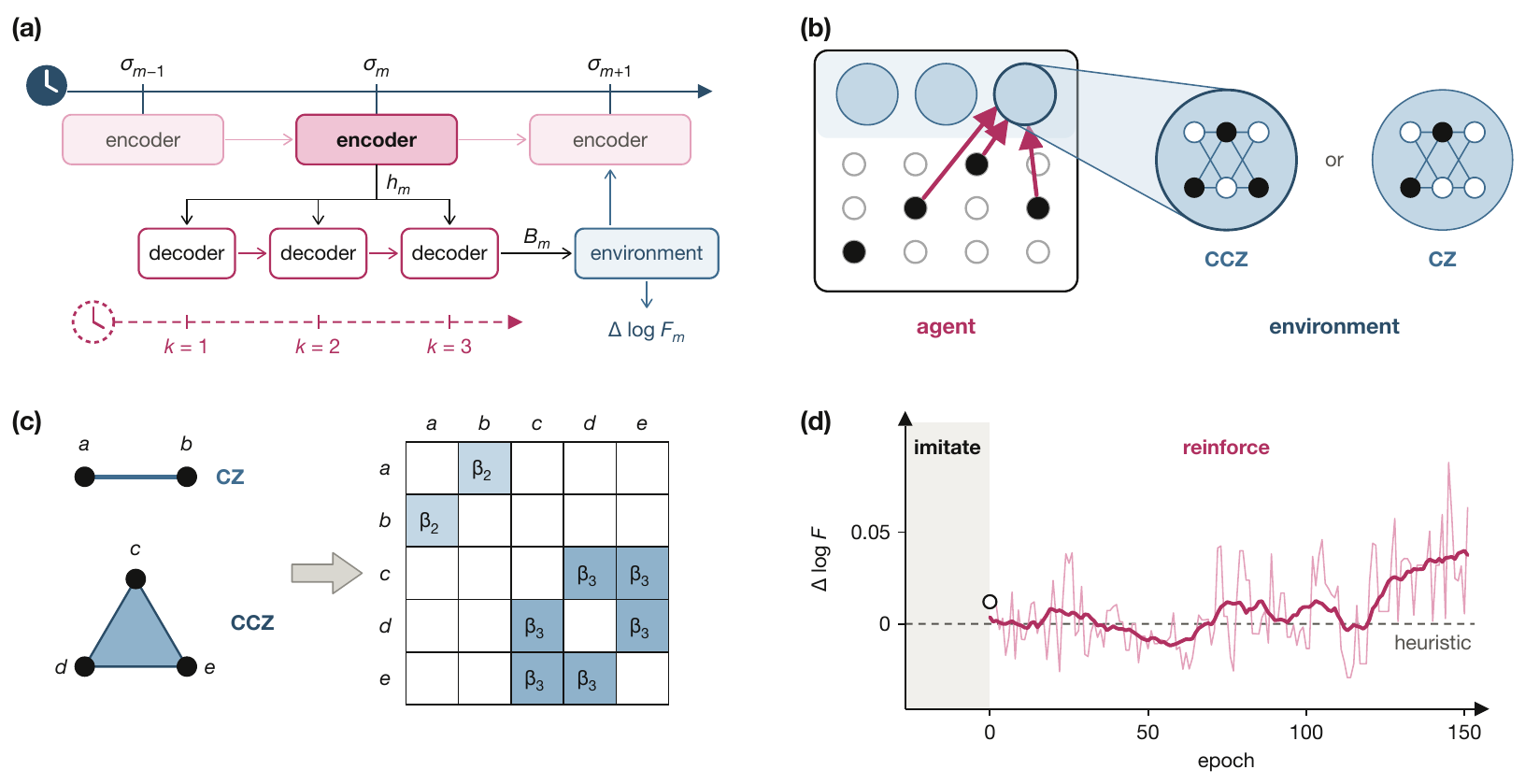}
\caption{
{\bf Two-clock architecture and physics-guided training of NACA.}
As in Fig.~\ref{fig:1}, slate blue denotes device and circuit elements and raspberry denotes NACA.
(a) The encoder (filled) runs once per batch on the device clock (solid) to summarize the state $\sigma_m$ and prior decisions (light arrows) into a context vector $h_m$.
On the fictitious clock (dashed), the decoder (outlined) selects one atom--destination pair per step $k$.
The environment (slate blue) executes the completed batch $B_m$, returns $\sigma_{m+1}$, and scores the batch by $\Delta\log F_m$.
(b) The agent selects an entangling site for each gate (left), while the environment places the atoms onto six micro-sites, assigning a CCZ triple to a triangle or a CZ pair to two corners (right; SM section A1).
(c) Active-stage gates enter atom self-attention as learned couplings, with $\beta_2$ linking each CZ pair ($a,b$; light blue) and $\beta_3$ shared across all three pairs of a CCZ triple ($c,d,e$; dark blue).
(d) Log-fidelity gap $\Delta\log F=\log F_{\mathrm{NACA}}-\log F_{\mathrm{heuristic}}$ (distinct from the per-batch $\Delta\log F_m$ in panel~(a)) during reinforcement learning on 25-qubit Shor-code preparation, shown per epoch (thin line) and as a 15-epoch running mean (thick line).
The shaded region indicates heuristic imitation (not plotted), the open circle its final checkpoint, and the dashed line the heuristic baseline.
}
\label{fig:2}
\end{figure*}

\para
By contrast, NACA constructs the whole world-line bundle as an RL agent.
In RL, an agent repeatedly observes the \emph{state} of an \emph{environment}, takes an \emph{action} that updates that state, and receives a \emph{reward}.
Training produces a \emph{policy} that maps states to actions aiming to maximize the reward accumulated over the full sequence~\cite{sutton2018rl,bertsekas1996ndp}.
For NACA, the environment is a classical device model that tracks atom positions, determines which moves the hardware allows, and scores each completed batch by its physical fidelity.
The state before batch $m$ is $\sigma_m=(X_{m-1},B_{m-1},\ell_m)$, comprising the current configuration $X_{m-1}$, the previous batch $B_{m-1}$, and the active stage $\ell_m$.
The action is the batch $B_m$, which carries the cross-section $X_{m-1}$ to $X_m$, and the reward is built from its transport contribution $\Delta\log F_m$ to the log fidelity, computed directly from its transfer count and duration via Eq.~\eqref{eq:functional} [Fig.~\ref{fig:2}(a)].
In this manner, each batch selects destinations and concurrent moves together.
Here, the bundle's cross-section at each pulse emerges from the preceding batch's movement, rather than being given at the outset.
NACA tames the intractable search by constructing each schedule one batch at a time, and then learning by scoring its self-generated schedule with Eq.~\eqref{eq:functional}.
Although this sequential approach offers no guarantee of optimality, it yields high-fidelity schedules offline.
Moreover, because the reward accumulates over the full schedule, the policy can learn to accept a batch that is slower on its own when it reduces the strokes needed later.

\para
The above RL formulation does not by itself guarantee that such an agent can be trained, because of the complexity of what constitutes an \emph{action} for the problem at hand.
Unlike typical RL problems where an action is one choice from a short list, strategically choosing a transport batch $B_m$ faces two obstacles.
First, candidate batches are too many to score, since $N$ atoms and $S$ sites allow up to $2^{N\times S}$ of them [Fig.~\ref{fig:1}(b), top].
Second, valid schedules are rare, since validity requires every batch to be executable and the circuit to be completed as a whole.
We overcome the first obstacle by introducing a second clock.
Within one tick of the device clock, the policy assembles a batch over $k$ steps in \emph{fictitious time}, adding one atom--destination pair per step [Fig.~\ref{fig:1}(b), bottom].
Each step selects from at most $N\times S$ pairs, depending on the pairs already chosen and the configuration they define.
Only the completed batch $B_m$ advances the device clock by executing all assembled moves in one stroke, so the policy simultaneously chooses destinations and groups concurrent moves, without ever enumerating candidate batches.

\para
The second obstacle is too many ways to fail.
At the batch scale, AOD constraints rule almost every candidate inadmissible [Fig.~\ref{fig:1}(c), top].
A common remedy for inadmissible actions in RL is to discourage such actions by penalty.
However, when we screened moves after sampling and penalized invalid choices during training on the 25-qubit Shor-code state-preparation circuit (Sec.~\ref{sec:results}), none of the evaluated rollouts completed the circuit within the batch limit (SM section C1, Fig.~S3).
Hence, instead of simply penalizing inadmissible actions after the fact, we use a stricter approach that leverages the second clock.
Because all hardware rules can be checked for a candidate pair against the pairs already in the batch, NACA updates an action mask after every fictitious step and samples the next pair only from those still allowed.
For example, once one atom's destination is fixed, the mask preemptively rules out any move that goes against AOD constraints.
Every completed batch is thus executable by construction, since hardware constraints are embedded into the action space.
Specifically, the physical mask $\mathcal{A}_{\mathrm{phys}}$ enforces AOD ordering and capacity, site occupancy, and gate geometry. On the other hand, compiler priors $\mathcal{A}_{\mathrm{prior}}$ restrict moves to atoms needed in the current or lookahead stages and assign each gate's atoms to a shared entangling site.
We sample from $\mathcal{A}=\mathcal{A}_{\mathrm{phys}}\cap\mathcal{A}_{\mathrm{prior}}$ and test both sets separately (SM sections B1c and C1, Fig.~S3).

\para
At the scale of an entire world line, a sequence of executable batches may not amount to a compilation.
For instance, a sequence can stall with no admissible move left, or continue without finishing the circuit.
Unfortunately, an unfinished schedule does not have any fidelity to guide its improvement [Fig.~\ref{fig:1}(c), bottom].
With the full mask, the untrained policy completed no training episode on the 25-qubit circuit (SM Fig.~S5).
Because the second clock represents any batch as a sequence of atom--destination pairs, we warm-start NACA by replaying heuristic schedules in the environment as demonstrations (SM section C1, Fig.~S4).
Imitating these demonstrations provides a starting policy that completes every training episode (SM section C2, Fig.~S5), which RL then refines against Eq.~\eqref{eq:functional}.

\para
Figure~\ref{fig:2}(a) shows NACA's architecture organized around the two clocks, where the \emph{encoder} works according to the device clock and the \emph{decoder} works according to the fictitious clock.
Following sequence-to-sequence models~\cite{vaswani2017attention}, an encoder ``summarizes'' the state $\sigma_m$, a bounded history of prior selections, and upcoming circuit stages into a context vector $h_m$.
We initialize this encoder with the weights of a small, text-pretrained language model~\cite{biderman2023pythia} so training starts ready to capture correlations across the input sequence (SM section C1, Fig.~S2).
The decoder generates the next batch one atom--destination pair per fictitious time step, using a small attention network over atoms without pretraining.
At each step $k$, the decoder embeds provisional atom positions and each atom's circuit role, together with context vector $h_m$, and applies self-attention across atoms.
The decoder then scores candidate pairs by matching atom and site representations.
It then samples the next move from the admissible set, which the environment updates after every fictitious time step.
The split of responsibility between the encoder and decoder reflects how the device clock and fictitious clock evolve.
The encoder run and the context vector $h_m$ computation occur once per device-clock tick, timed with a batch execution.
In contrast, the decoder runs at each fictitious time step $k$ to update the provisional configuration and admissible pairs.
Once the stage is ready, no admissible pair remains, or cleanup finishes, the environment executes the completed batch $B_m$ and returns the next state $\sigma_{m+1}$ to the encoder.
At this point, the environment also scores the batch by $\Delta\log F_m$ [Fig.~\ref{fig:2}(a); SM section B1].
This score is the physical part of the reward that steers learning.

\para
In the above architecture, we hardcode two symmetries of the entangling gates into the policy: the equivalence of different arrangements within an entangling site, the micro-configurations, and the symmetry of all the native entangling gates under permutation of involved atoms [Figs.~\ref{fig:2}(b) and~\ref{fig:2}(c)].
Leveraging the first symmetry, we coarse-grain over physically equivalent micro-configurations by having NACA choose only which entangling site hosts each gate, leaving placement within that site to the environment [Fig.~\ref{fig:2}(b)].
This coarse-graining shrinks the action space and places CCZ triples on the same footing as CZ pairs (SM section A1).
We ensure the second symmetry by letting active-stage gates enter the decoder's self-attention in a permutation-symmetric manner, through one coupling $\beta_2$ for each CZ pair and one coupling $\beta_3$ for all three pairs of a CCZ triple [Fig.~\ref{fig:2}(c); SM section B1].
Because the decoder shares this gate representation across register sizes and gate arities, a single policy can apply to different register sizes and even compile native-CCZ circuits when trained only on CZ gates by reusing $\beta_2$ on every pair in a triple (Sec.~\ref{sec:circuit-design}).

\para
By hardcoding physical symmetry into the policy, NACA's training separates the search for executable schedules from the optimization of their fidelity.
We initialize proximal policy optimization~\cite{schulman2017ppo} from a heuristic imitation checkpoint that already completes circuits, then let RL improve the full-schedule fidelity of Eq.~\eqref{eq:functional}.
As Fig.~\ref{fig:2}(d) shows, the learned policy surpasses the heuristic that supplied its demonstrations by trading off transfers and dephasing.
The training return adds shaping terms favoring completion and fewer steps and batches, while physical log fidelity ranks the top episodes retained for each update (SM sections A3c and B2).
All shaping is excluded from checkpoint selection and evaluation, so every reported fidelity is scored strictly by Eq.~\eqref{eq:functional}.
Because the policy representation carries across circuit sizes, only the smallest benchmark in each family starts from heuristic imitation, while larger circuits warm-start from the preceding size and deep adders use subcircuit training (SM section B2).
For native-CCZ adders, where the heuristic provides no demonstrations, the smallest (18-qubit) adder starts from the 25-qubit Shor-code imitation checkpoint and larger ones warm-start from the preceding size, already drawing on transfer across circuit families and gate arities.

\section{Compilation quality and its physical sources}\label{sec:results}

\begin{figure*}[t]
\centering
\includegraphics[width=\linewidth]{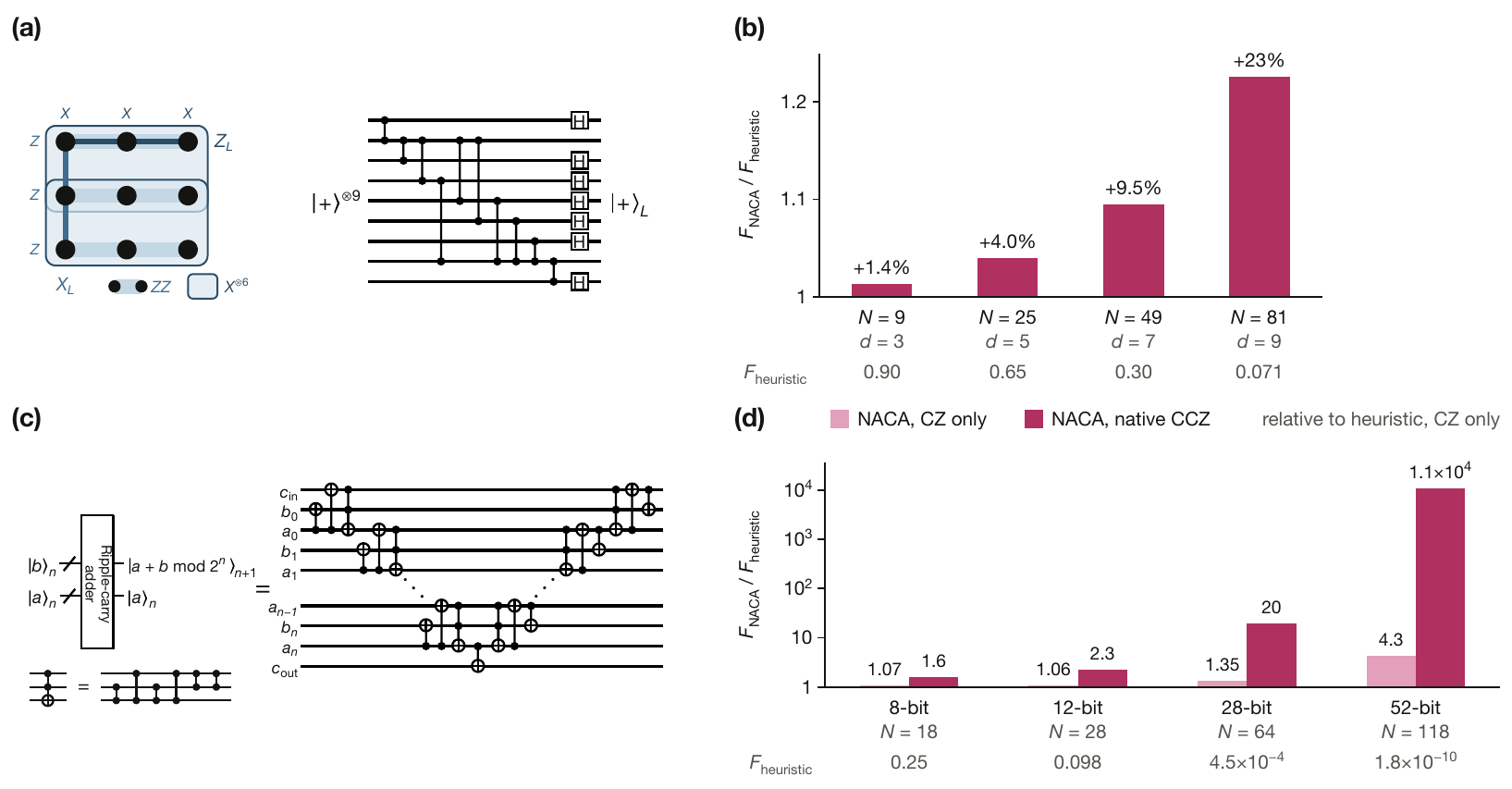}
\caption{
{\bf Fidelity gain from learned transport and native three-qubit gates.}
Top row: Shor-code state preparation; bottom row: ripple-carry addition.
(a) The $d=3$ Shor code (left) and the circuit that prepares its logical state $|+\rangle_L$ from $|+\rangle^{\otimes 9}$ (right).
Slate blue denotes $Z$ operators and dark slate denotes $X$ operators, with light bars and outlined blocks for stabilizers and solid lines for logical operators.
Stabilizers are $ZZ$ on row bonds and $X^{\otimes 6}$ on adjacent rows; logical operators are $Z_L=XXX$ along a row and $X_L=ZZZ$ down a column.
In the circuit, linked filled dots denote CZ gates and squares denote Hadamard gates.
(b) Ratio of modeled fidelities [Eq.~\eqref{eq:functional}], $F_{\mathrm{NACA}}/F_{\mathrm{heuristic}}$, for Shor-code preparation from $d=3$ to $d=9$, with the percentage gain above each bar.
The row below the axis gives the heuristic's modeled fidelity $F_{\mathrm{heuristic}}$.
(c) Ripple-carry addition of two $n$-bit operands~\cite{cuccaro2004adder} (left) and its circuit (right); filled dots denote controls and circled plus signs denote targets.
Each Toffoli gate is decomposed into six CZ gates by the standard Clifford+T decomposition (bottom left), shown without single-qubit gates.
CZ-decomposed instances are from QASMBench~\cite{li2023qasmbench}; $N$ includes carry qubits (SM section B3).
(d) The same ratio for the ripple-carry adders of (c) on a logarithmic axis, showing NACA on the CZ-decomposed circuit (light) and with native CCZ gates (dark), both relative to the heuristic on the CZ-decomposed circuit.
In (b) and (d), NACA policies are trained per circuit, and each value is the best of 512 NACA rollouts or 512 heuristic parameter settings (SM section B2).
}
\label{fig:3}
\end{figure*}

\para
We use two benchmarks to test whether NACA can learn to produce schedules with higher modeled fidelity than the heuristic compiler it started off imitating.
The first benchmark is Shor-code state preparation, where both compilers are given an identical platform-native circuit.
A gain in modeled fidelity would show that NACA has learned better ways to weave atom world lines to prepare the same state.
The second benchmark, ripple-carry addition, tests whether any transport advantage goes beyond state preparation.
By comparing NACA's schedules using native CCZ gates with those using CZ decompositions, we also measure how the fidelity gain from retaining three-qubit gates scales with adder size.
For each circuit, we train a separate policy using the within-family warm starts of Sec.~\ref{sec:naca} and compare NACA with the routing-aware heuristic~\cite{wille2023qmap,stade2025routing,stade2025search} by taking the highest modeled fidelity under Eq.~\eqref{eq:functional} among 512 candidate schedules per compiler (SM sections A2 and B2).
Evaluating all 512 NACA rollouts takes longer than the heuristic sweep on every benchmark. On nine of the twelve benchmark circuits tested below, however, the trained policy matches in expectation the best modeled fidelity of the heuristic sweep in less time than the sweep takes, with NACA timed in amortized GPU time (SM section C2, Fig.~S6).

\para
The distance-$d$ Shor code encodes one logical qubit in $d^2$ physical qubits to protect it against both bit and phase errors.
The logical $|+\rangle_L$ state preparation circuit uses only native CZ gates to entangle the atoms, as illustrated for $d=3$ in Fig.~\ref{fig:3}(a).
Across code distances $d=3,5,7,9$, both compilers must bring the same pairs of atoms together in the same order.
The gate factor in Eq.~\eqref{eq:functional} is therefore the same for both, leaving the transfer count and execution time to determine their relative fidelity.
At every code distance tested, NACA achieves higher modeled fidelity, showing that the policy has learned to coordinate the same entangling encounters at a lower combined cost in trap transfers and register-wide dephasing than at the start.
Because Eq.~\eqref{eq:functional} is a product over transfers and an exponential in execution time, savings in transfers and duration compound in the fidelity ratio.
Larger circuits offer more opportunities to reduce transport overhead, and each unit of time saved reduces dephasing across all $N$ atoms.
Correspondingly, the observed gain grows from 1.4\% on nine atoms to 23\% on 81, even as both fidelities fall [Fig.~\ref{fig:3}(b)].

\para
A ripple-carry adder sums two $n$-bit integers by passing a carry from one bit position to the next [Fig.~\ref{fig:3}(c)].
Computing the carry repeatedly invokes a three-qubit Toffoli gate, so wider operands give the compiler more opportunities to exploit native CCZ gates.
The heuristic requires decomposing each Toffoli into six CZ gates and single-qubit rotations.
We first give NACA the same decomposed circuit to isolate the gain from learned transport.
Its modeled fidelity exceeds the heuristic's by 7\% on the 18-qubit adder and by a factor of 4.3 on the 118-qubit adder [Fig.~\ref{fig:3}(d)].
We then compare NACA's CZ-only schedules with those it produces when allowed to use native CCZ gates.
Each Toffoli now requires a single three-atom encounter in place of six pairwise encounters, a saving that recurs as the carry propagates.
On the 64-qubit adder, this reduces 455 CZ gates across 181 entangling stages to 119 CZ and 56 CCZ gates across 106 stages.
As these reductions in gate count and transport overhead accumulate along the carry chain, they compound under Eq.~\eqref{eq:functional}.
Relative to its CZ-only schedules, retaining native CCZ gates raises NACA's modeled fidelity by a factor of 1.5 at 18 qubits and about 2,500 at 118 qubits [Fig.~\ref{fig:3}(d)].
Together with the gain from learned transport, this brings the advantage over the CZ-only heuristic to four orders of magnitude on the largest adder.

\section{Transferable compilation and circuit design}\label{sec:circuit-design}

\begin{figure*}[t]
\centering
\includegraphics[width=\linewidth]{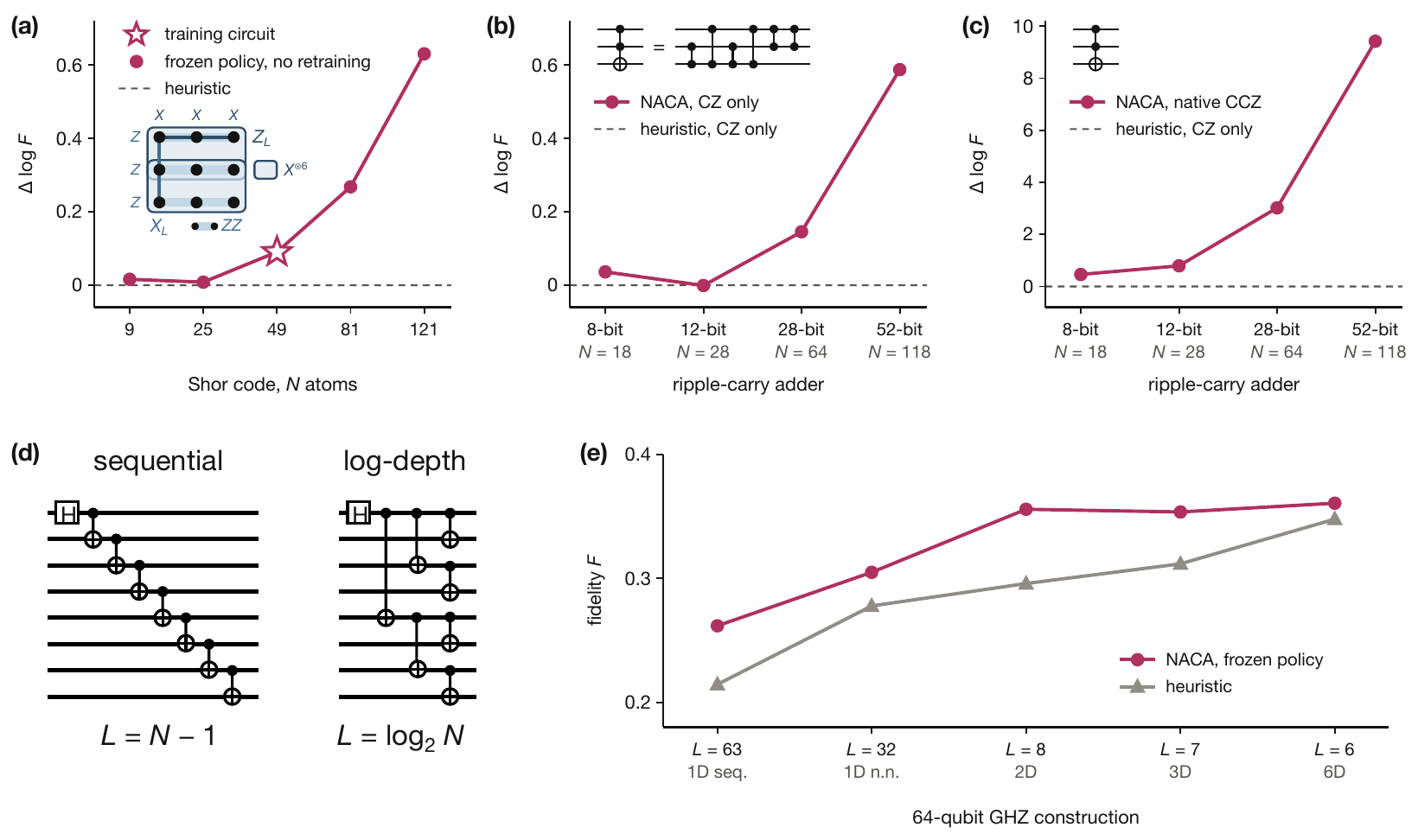}
\caption{%
{\bf Frozen-policy evaluation and comparison of circuit designs.}
All NACA results use one policy trained on the 49-qubit Shor-code circuit, warm-started from the 9- and 25-qubit circuits, and then frozen; each value is the best of 512 rollouts from the two checkpoints of that training run (SM section B2).
(a--c) Log-fidelity gap $\Delta\log F=\log F_{\mathrm{NACA}}-\log F_{\mathrm{heuristic}}$ for Shor-code preparation, CZ-only adders, and native-CCZ adders, respectively.
Both adder comparisons use the heuristic's CZ-only compilation as the reference.
(d) Eight-qubit GHZ preparation circuits; squares denote Hadamard gates and linked filled dots and circled plus signs denote controlled-NOT gates.
(e) Modeled fidelity $F$ [Eq.~\eqref{eq:functional}] for five 64-qubit GHZ constructions, each with 63 two-qubit gates; $L$ denotes entangling depth. The constructions use a 64-site chain (1D), an $8\times 8$ square lattice (2D), a $4\times 4\times 4$ cubic lattice (3D), and a six-dimensional hypercube (6D), with gates between nearest neighbors.
}
\label{fig:4}
\end{figure*}

\para
In Sec.~\ref{sec:results}, NACA achieved higher modeled fidelity on the benchmark circuits, but training a policy for each circuit incurs a computational cost.
We now test how far a policy trained on Shor-code state preparation transfers without further training, from changes in register size to arithmetic circuits requiring three-atom encounters.
We also explore circuit--compiler co-design by comparing different circuits and compilations for preparing the same state.
In particular, we test whether it is always beneficial to minimize the circuit depth.
The modeled fidelity of each compiled schedule lets us judge when additional trap transfers associated with depth reduction erode the gain from saved time.

\para
To test whether the learned transport strategy generalizes, we freeze the policy trained on the 49-qubit Shor-code circuit for every comparison in Fig.~\ref{fig:4}. The star in panel (a) marks its training circuit.
Notice the 81- and 121-qubit circuits prepare the Shor-code sizes NACA has not encountered in this demonstration.
Surprisingly, the frozen NACA policy retains a fidelity advantage over the heuristic compiler on these larger, unseen registers.
Ripple-carry addition changes which atoms entangle, compared to the Shor-code preparation. On identical CZ-only adders, the same policy improves on the heuristic at 8, 28, and 52 bits and nearly ties it at 12 bits ($\Delta\log F=-0.0007$) [Fig.~\ref{fig:4}(b)].
We confirm that a successful transfer also occurs in the reverse direction, from an 8-bit adder to Shor-code preparation (SM Fig.~S7).

\para
The native-CCZ adder tests another type of transfer. A policy trained on Shor-code preparation has only seen CZ pairs, yet it must now bring three atoms to a common site.
The gate representation of Sec.~\ref{sec:naca} lets us use the learned pair coupling $\beta_2$ on each of the three pairs within a CCZ triple, with the policy weights frozen (SM section B1b).
The resulting log-fidelity advantage grows from $+0.46$ at 8 bits to $+9.4$ at 52 bits relative to the heuristic's CZ-only compilation [Fig.~\ref{fig:4}(c)].
As in Fig.~\ref{fig:3}(d), that margin includes the benefit of native gates. Here, however, the policy reaches the reported margin on a circuit family and gate arity outside of its training~\cite{nakaji2025quantum}.\footnote{Re-evaluating the frozen-policy schedules of Figs.~\ref{fig:4}(a)--(c) across varied device parameters while letting the heuristic reselect its best setting shows that longer coherence times or noisier transfers erase the CZ-only advantage on several circuits. In contrast, the native-CCZ advantage persists throughout the examined range (SM Fig.~S9).}

\para
Successful transfers inspire exploration of circuit--hardware co-design~\cite{zhou2025opportunities,xu2024constant,liu2026architecture,lopes2026oqft,wang2022quantumnas,escofet2026pruning} by comparing different circuits for the same outcome.
We use the same frozen policy to compile five circuits that prepare the same 64-qubit GHZ state with 63 two-qubit gates.
For this state preparation, rearranging which atoms meet allows more gates to run in parallel and reduces the circuit depth [Fig.~\ref{fig:4}(d)].
When using the heuristic compilation, modeled fidelity improves with the depth reduction all the way down to depth $L=6$. While NACA achieves higher fidelity on all five constructions, its gain upon depth reduction nearly saturates at $L=8$ [Fig.~\ref{fig:4}(e)].
The saturation follows from the trade-off of Sec.~\ref{sec:naca}.
Under Eq.~\eqref{eq:functional}, an additional transfer costs as much fidelity as $T_2\lvert\log f_{\mathrm{tr}}\rvert/N\approx 23~\mu$s of execution time on 64 atoms, so a shallower circuit pays only if it saves more time than that for each transfer it adds (SM section A3 and Fig.~S8).
From depth eight to six, the heuristic saves about 210~$\mu$s per added transfer. In contrast, NACA, whose depth-eight schedule already runs in 7.8~ms against the heuristic's 12.8~ms, saves about 30~$\mu$s.
How much fidelity a shallower construction gains, and when that gain justifies its extra transfers, therefore depends on the compiler as well as the device.\footnote{As the transfer-to-dephasing ratio varies with device parameters, the model predicts shifts in which 64-qubit GHZ construction achieves the highest fidelity under NACA, a crossing that hardware experiments can directly test (SM Fig.~S8(b)).}

\section{Discussion and outlook}\label{sec:discussion}

\para
We formulated the neutral-atom compilation problem as weaving atom world lines through prescribed entangling encounters, where decisions are coupled across the full length of world lines.
To learn a transport policy that optimizes full-schedule fidelity, NACA separates strategic planning of a stroke from its execution.
Specifically, NACA assembles each physical stroke from a sequence of admissible moves on a fictitious clock.
Using fictitious time steps makes a stroke's combinatorial space tractable and lets the policy choose destinations and concurrent moves together rather than pinning placements before routing.
On Shor-code state preparation, NACA outperforms the heuristic on identical circuits at every distance tested, reaching a 23\% gain on 81 atoms (Sec.~\ref{sec:results}).
On ripple-carry adders, NACA compiles hardware-native CCZ gates directly rather than decomposing them into pairs as the heuristic must, reaching a four-order-of-magnitude advantage at 118 qubits.
Because the policy encodes gate interactions rather than fixed qubit labels, we found the learned policy to successfully transfer without retraining to larger registers, other circuit families, and native three-qubit gates.

\para
Viewing compilation as world-line control challenges the common assumption that shallower circuits are always better. Under this assumption, a circuit is designed first and then compiled in a separate step. However, because physical fidelity depends on the atom world lines required to realize a circuit's entangling encounters, changes in device characteristics can affect which circuit is more favorable at compilation.
In our 64-qubit GHZ study, we find the extra trap transfers needed to go from depth eight to depth six nearly cancel the gain from shorter depth (Sec.~\ref{sec:circuit-design}).
NACA's transferable compilation can facilitate circuit--compiler co-design by letting designers weigh different candidate circuits based on compiled transport cost.
Looking ahead, incorporating trajectory-dependent dephasing and logical error rates will extend NACA's reach to fault-tolerant circuits~\cite{bluvstein2024logical}.

\para
Training agents to act reliably in the physical world remains a central challenge in contemporary AI research~\cite{physicalai2026editorial}.
We have shown that neutral-atom compilation is a setting where the physical AI challenge becomes tractable because the relevant physics can be captured in the reward and in the action-space design.
Specifically, we separated decisions that depend on the agent from those that can rely on known physical rules.
In the reward, Eq.~\eqref{eq:functional} then scored complete schedules through transfer counts, execution times, and measurable device parameters.
This points to a broader opportunity for physical AI wherever known physics isolates the decisions that matter for control and supplies a compact measure of their consequences.

\begin{acknowledgments}
We thank Yuri Lensky, Kilian Q. Weinberger, Linxi Zhao, Jin Peng Zhou, and Dongyoung Go for helpful discussions.
HK, YX, and E-AK acknowledge support from the NSF through OAC-2118310 and DMR-2433348.
The computation was done using a high-performance computing cluster established through support from the Gordon and Betty Moore Foundation's EPiQS Initiative, Grant GBMF10436, to E-AK.
\end{acknowledgments}

\bibliography{references}

\end{document}